\documentclass[aps,pra,reprint,superscriptaddress,floatfix]{revtex4-2}

\usepackage{amsmath,amssymb,bm,booktabs,graphicx}
\usepackage[nopatch=footnote]{microtype}
\usepackage{xcolor}
\usepackage{ulem}
\begin{document}

\title{Ab initio electronic coupling for asymmetric $\ell$-type doubling in YbOH}

\author {Leonid V. Skripnikov} 
\email[Corresponding author: ]{skripnikov_lv@pnpi.nrcki.ru}
\email{leonidos239@gmail.com}
\homepage{http://www.qchem.pnpi.spb.ru}
\author {Alexander Petrov} 

\affiliation{Petersburg Nuclear Physics Institute named by B.P. Konstantinov of National Research Centre ``Kurchatov Institute'', Gatchina, 1, mkr. Orlova roshcha, 188300, Russia}
\affiliation{St. Petersburg State University, St. Petersburg, 7/9 Universitetskaya nab., 199034, Russia} 

\begin{abstract}
In the first excited bending state of $^{174}$YbOH, the $J=1/2$ and $J=3/2$ parity doublets of the lowest rotational level ($N=1$) have unequal parity splittings. A Hund's case~(c) model reproduces this asymmetry by fitting the strength of an electronic angular-momentum matrix element that depends on the bending angle. The contribution to the asymmetry obtained from the \textit{ab initio} electronic coupling is consistent with the spectroscopic estimate. Electron correlation substantially increases the coupling and is essential for this agreement.
\end{abstract}

\maketitle

\section{Introduction}

A permanent electron electric dipole moment ($e$EDM) would violate parity and time-reversal symmetries. Searches for the $e$EDM test physics beyond the Standard Model~\cite{Roussy2023}. Laser-coolable polyatomic molecules offer long coherence times, large effective electric fields, and closely spaced levels of opposite parity~\cite{Isaev2016,Kozyryev2017}. A modest laboratory electric field mixes these levels and orients the molecule~\cite{Kozyryev2017,PetrovZakharova2022}. Reversing the internal field relative to the electron spin changes the sign of the $e$EDM shift and helps distinguish it from systematic shifts.

YbOH has a large effective electric field for the $e$EDM~\cite{Denis2019}, and laser cooling of $^{174}$YbOH has been demonstrated~\cite{Augenbraun2020}. YbOH has also been proposed as a probe of parity- and time-reversal-violating electron--nucleus and electron--electron interactions mediated by axionlike particles~\cite{Maison2021AxionEN,Maison2021AxionEE}. The parity doublets of the first excited bending state also play a role in proposed searches for the $e$EDM and the nuclear magnetic quadrupole moment with the isoelectronic ion $\mathrm{LuOH}^{+}$~\cite{Maison2022LuOH,Kurchavov2023LuOH}.

We consider the first excitation of the doubly degenerate bending mode of YbOH in the $\widetilde X\,{}^2\Sigma^+$ electronic state. We denote this state by $\widetilde X(010)$. The bending quantum number is $v_2=1$. Coupling between the two bending basis functions with $m=\pm1$ gives $\ell$-type doublets with two levels of opposite parity, where $m$ is projection of vibrational momenta $l$ on molecular axis. Optical spectroscopy resolved the rovibronic levels of $\widetilde X(010)$ in $^{174}$YbOH~\cite{Jadbabaie2023}. Coherent control and long parity-doublet coherence times have been demonstrated in optically trapped CaOH~\cite{Anderegg2023,Robichaud2026}.

In Hund's case~(b), the lowest rotational level has $N=1$. The rovibrational angular momentum $\bm N$ couples with the electron spin $\bm S$ to give $\bm J=\bm N+\bm S$, the total angular momentum excluding nuclear spin. We denote the field-free parity splitting as $\Delta_J=E(J,+)-E(J,-)$, where $+$ and $-$ are the two parities and the energies exclude hyperfine structure. The splittings $\Delta_J/h$ inferred from spectroscopy are 18.5~MHz for $J=3/2$ and 35.0~MHz for $J=1/2$~\cite{Jadbabaie2023,Petrov2024Parity}. At a given electric field, the mixing of opposite-parity levels depends on the Stark matrix elements and on the field-free gaps. The two gaps thus enter separately in calculations of the field-dependent level energies and of the molecular polarization that determines the $e$EDM shift~\cite{PetrovZakharova2022,Petrov2024Parity}. Ramsey spectroscopy has demonstrated clock transitions with reduced electric- and magnetic-field sensitivities in this same $N=1$ level of $^{174}$YbOH. To model their response to the applied fields, Ref.~\cite{Takahashi2026} used an effective Hamiltonian that includes the spin-dependent contribution to $\ell$-doubling.

In the spectroscopic Hamiltonian, ordinary $\ell$-doubling gives the same contribution to both splittings. Their difference of 16.5~MHz therefore isolates the parity-dependent spin-rotation contribution. A fit in Hund's case~(b) gives $p_G/h=-11(1)$~MHz for the coefficient of this interaction~\cite{Jadbabaie2023}. Fits to the bending-state spectra of $^{171}$YbOH and $^{173}$YbOH give $p_G/h=-11(3)$ and $-13(5)$~MHz, respectively~\cite{Takahashi2023Clock}.

Ref.~\cite{Petrov2024Parity} used a Hund's case~(c) basis, in which $\omega$ is the projection of the combined electronic and bending angular momentum on the molecular axis. The model reproduced the asymmetry by fitting the coefficient of an electronic angular-momentum matrix element that depends on the bending angle. The splitting difference in one bending level primarily constrains the vibrational average of this coupling. Its angular dependence is needed to evaluate the average in other bending states. Here we calculate the matrix element \textit{ab initio} and test whether its vibrational average accounts for the observed asymmetry.

\section{Theory}
\label{sec:theory}

\begin{figure}[!htbp]
\centering
\includegraphics[width=\columnwidth]{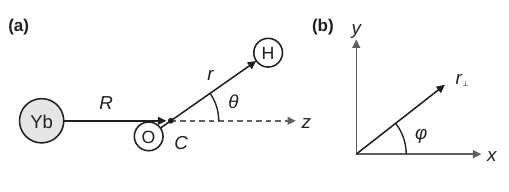}
\caption{Jacobi coordinates of YbOH in the molecular plane (a)
and their projection onto the molecular $xy$ plane (b). $C$ is the
center of mass of OH, and $\bm r_\perp$ is the projection of
$\bm r$ onto the $xy$ plane.}
\label{fig:jacobi}
\end{figure}

Figure~\ref{fig:jacobi} shows the Jacobi coordinates for YbOH molecule. The vector $\bm R$ points from Yb to the center of mass of OH and defines the molecular $+z$ axis. The vector $\bm r$ points from O to H. The vectors have lengths $R$ and $r$, and the angle between them is $\theta$. The linear configuration Yb--O--H has $\theta=0$. For a bent configuration, $\varphi$ is the azimuth of $\bm r_\perp$, measured from $+x$ toward $+y$. At fixed $R$ and $r$, we use the Hamiltonian~\cite{Petrov2024Parity},
\begin{align}
 H &= H_{\rm mol}+H_{\rm hfs}+H_{\rm ext},\\
 H_{\rm mol} &= B_R\bigl(\bm J-\bm J^{\rm e-v}\bigr)^2
              +B_r\bm J_v^2+V(\theta),\label{eq:mol}\\
 \bm J^{\rm e-v} &= \bm J^{\rm e}+\bm J_v,\quad
 B_R=\frac{\hbar^2}{2\mu R^2},\quad B_r=\frac{\hbar^2}{2\mu_{\rm OH}r^2}.
\end{align}
Here $\mu$ and $\mu_{\rm OH}$ are the Yb--OH and O--H reduced masses. $\bm J$ is the total angular momentum excluding nuclear spin, $\bm J^{\rm e}$ is the total electronic angular momentum (orbital plus spin), and $\bm J_v$ is the vibrational angular momentum and generates rotations of the OH vector $\bm r$. We denote the bending potential in the ground electronic state by $V(\theta)$.
To calculate the field-free splittings without hyperfine structure, we set $H_{\rm hfs}$ and $H_{\rm ext}$ to zero. The $x$ and $y$ terms in $-2B_R\bm J\cdot\bm J^{\rm e}$ in Eq.~\eqref{eq:mol} give the electronic Coriolis interaction
\begin{equation}
 H_{\rm Cor}^{\rm e}=-B_R J_-J^{\rm e}_+ + \text{H.c.},
 \qquad J^{\rm e}_+=J^{\rm e}_x+iJ^{\rm e}_y.
 \label{eq:cor}
\end{equation}
Here $J_-=J_x-iJ_y$, and H.c.\ denotes the Hermitian conjugate. The angular-momentum components refer to the molecular axes.

At linearity, the two electronic states have $J_z^{\rm e}$ eigenvalues $\Omega=\pm1/2$. For the bent molecule in the reference plane $\varphi=0$, we choose  $\Psi_\Omega(\theta)$ to diagonalize the matrix of $J_z^{\rm e}$ within the electronic doublet, using the signs of the eigenvalues to assign the labels. We fix the relative phase by taking the $J^{\rm e}_+$ matrix element from $\Omega=-1/2$ to $+1/2$ to be real and positive.

We use the angular basis equal to that of Ref.~\cite{PetrovZakharova2022}.
Omitting the separate proton-spin function, we write the Hund's case~(c)
basis function as
\begin{equation}
 \Psi_{\Omega m\omega}(\theta,\varphi)\,
 \frac{\chi_{v_2m}(\theta)}{\sqrt{2\pi}}\,
 \Theta^J_{M_J\omega}(\alpha,\beta).
 \label{eq:basis}
\end{equation}
The function $\Psi_{\Omega m\omega}$ contains all the dependence on $\varphi$,
\begin{equation}
 \begin{aligned}
 \Psi_{\Omega m\omega}(\theta,\varphi)
 &=e^{im\varphi}\bigl[e^{i\Omega\varphi}
    e^{-i\varphi J_z^{\rm e}}\Psi_\Omega(\theta)\bigr]\\
 &=e^{i\omega\varphi}e^{-i\varphi J_z^{\rm e}}\Psi_\Omega(\theta),
 \quad \omega=m+\Omega .
 \end{aligned}
 \label{eq:internal-phase}
\end{equation}
The rotation in brackets acts on the electronic spatial and spin variables.
Together with the phase $e^{i\Omega\varphi}$, it gives the axial-rotation
form of the electronic basis. In the bending basis, the integer $m$ is the projection of the vibrational angular momentum on the molecular $z$ axis. The bending wave function, including its azimuthal dependence, in this basis is
$\chi_{v_2m}(\theta)e^{im\varphi}/\sqrt{2\pi}$. We expand its polar
part as
\begin{equation}
 \frac{\chi_{v_2m}(\theta)}{\sqrt{2\pi}}
 =\sum_{\ell\ge |m|}c_\ell^{v_2m}\mathcal P_{\ell m}(\theta).
 \label{eq:bend}
\end{equation}
Here $\mathcal P_{\ell m}=e^{-im\varphi}Y_{\ell m}(\theta,\varphi)$
is the polar part of a normalized spherical harmonic of degree $\ell$.
The normalization is
\begin{equation}
 \int_0^\pi\!|\chi_{v_2m}(\theta)|^2\sin\theta\,d\theta
 = 2\pi\int_0^\pi\!|\mathcal P_{\ell m}(\theta)|^2\sin\theta\,d\theta
 = 1.
 \label{eq:bending-normalization}
\end{equation}
We obtain $c_\ell^{v_2m}$ by diagonalizing the bending Hamiltonian $(B_R+B_r)\bm J_v^2+V(\theta)$ at fixed $m$.

The $z$ component of the vibrational angular momentum is
$J_{v,z}=-i\partial_\varphi$. As $\varphi$ varies, the OH vector rotates about $z$ while the molecular axes remain fixed relative to the laboratory frame. The function in Eq.~\eqref{eq:internal-phase} is therefore an eigenfunction of $J_z^{\rm e}+J_{v,z}$ with eigenvalue $\omega$. The rotation of $\bm R$ contributes no angular momentum along $\bm R$. Thus $\omega$ is also the projection of $\bm J$ on the molecular $z$ axis in Eq.~\eqref{eq:basis}.

The normalized rotational wave function $\Theta^J_{M_J\omega}(\alpha,\beta)$ depends on the Euler angles $\alpha$ and $\beta$, which are the azimuthal and polar angles of the molecular $z$ axis in the laboratory frame. Here $M_J$ is the projection of $\bm J$ on the laboratory $Z$ axis. The bending azimuth $\varphi$ enters through Eq.~\eqref{eq:internal-phase}.

We calculate a matrix element of the Coriolis interaction, Eq.~\eqref{eq:cor}, between the basis functions of Eq.~\eqref{eq:basis}. In the molecular frame, $J_-$ raises
$\omega$ at fixed $J$ and $M_J$,
\begin{equation}
 J_-\Theta^J_{M_J\omega}
 =\sqrt{J(J+1)-\omega(\omega+1)}\,
   \Theta^J_{M_J,\omega+1}.
 \label{eq:ladder}
\end{equation}
We consider the electronic matrix element of $J^{\rm e}_+$ between the initial state with $\Omega=+1/2$ and the final state with $\Omega'=-1/2$. This element is zero at $\theta=0$. At finite $\theta$, diagonalizing within the doublet still allows each $\Psi_\Omega(\theta)$ to contain several $J_z^{\rm e}$ components. The reverse matrix element can then be nonzero. With the phases of Eq.~\eqref{eq:internal-phase}, we have
\begin{gather}
 \begin{aligned}
 \langle\Psi_{-1/2,m',\omega'}|J^{\rm e}_+|
          \Psi_{+1/2,m,\omega}\rangle_{\rm e}
 &=e^{i(m-m')\varphi}M(\theta,\varphi),\\
 M(\theta,\varphi)&=e^{2i\varphi}M(\theta),
 \end{aligned}\label{eq:coupling-phase}\\
 M(\theta)=\langle\Psi_{-1/2}(\theta)|J^{\rm e}_+|
                  \Psi_{+1/2}(\theta)\rangle.\label{eq:target}
\end{gather}
The subscript $\mathrm e$ denotes integration over the electronic
variables. We obtain $M(\theta,\varphi)$ by taking the matrix element between
the electronic functions in brackets in Eq.~\eqref{eq:internal-phase}.
Its value at $\varphi=0$ is $M(\theta)$.

At fixed $J$ and $M_J$, let $|i\rangle$ and $|f\rangle$ be the $v_2=1$ basis functions in Eq.~\eqref{eq:basis} with $(m,\Omega)=(-1,+1/2)$ and $(+1,-1/2)$, respectively. Both states use the same polar function $\chi(\theta)$, the lowest solution of the auxiliary bending Hamiltonian for $|m|=1$. For this pair, the combined phase in Eq.~\eqref{eq:coupling-phase} is unity and the rotational matrix element in Eq.~\eqref{eq:ladder} is $J+1/2$. Integration over the bending angles then gives
\begin{align}
 \langle f|H_{\rm Cor}^{\rm e}|i\rangle
   &=-B_R(J+1/2)\overline M,\label{eq:cor-matrix}\\
 \overline M&=\int_0^\pi\!|\chi(\theta)|^2 M(\theta)
                \sin\theta\,d\theta.\label{eq:average}
\end{align}
The phase $e^{2i\varphi}$ in Eq.~\eqref{eq:coupling-phase} fixes the azimuthal index to $q=2$. Thus the spherical-harmonic expansion of $M(\theta,\varphi)$ contains $Y_{\lambda 2}(\theta,\varphi)=e^{2i\varphi}\mathcal P_{\lambda 2}(\theta)$ with $\lambda\ge|q|=2$. At $\varphi=0$, these harmonics reduce to the polar functions $\mathcal P_{\lambda 2}(\theta)$, which all contain a factor $\sin^2\theta$. Ref.~\cite{Petrov2024Parity} includes the lowest degree $\lambda=2$ (since there was only one experimental parameter that needed to be reproduced) and fits its coefficient $p_2$ to the spectrum. With our normalization, this gives
\begin{equation}
 2B_R M(\theta)\simeq p_2\mathcal P_{22}(\theta),\qquad
 \mathcal P_{22}(\theta)=\sqrt{\frac{15}{32\pi}}\sin^2\theta.
 \label{eq:p2}
\end{equation}
However, terms with $\lambda>2$ can also contribute to $M(\theta)$.

To compare with experiment, we use the field-free Hund's case~(b)
Hamiltonian for $\widetilde X(010)$ from Eq.~(3) of
Ref.~\cite{Jadbabaie2023}. Here $\bm N=\bm J-\bm S$ and $S=1/2$.
We write $m$ for the molecular-axis projection of $\bm N$, which
is denoted by $\ell$ in that reference. The Hamiltonian is
\begin{align}
 H^{\rm (b)}&=B(\bm N^2-m^2)
  +\gamma(\bm N\cdot\bm S-N_zS_z)+\gamma_G N_zS_z\notag\\
 &\quad+H_p+H_q,\label{eq:case-b-hamiltonian}\\
 H_p&=\frac{p_G}{2}\left(N_-S_-e^{2i\varphi}+\text{H.c.}\right),
 \label{eq:case-b-hp}\\
 H_q&=-\frac{q_G}{2}\left(N_-^2e^{2i\varphi}+\text{H.c.}\right).
 \label{eq:case-b-hq}
\end{align}
Here $B$ is the effective rotational constant, and $\gamma$ and
$\gamma_G$ are the transverse and axial spin-rotation constants.
The ladder operators refer to the molecular frame. For $N=1$, the ordinary $\ell$-doubling term $H_q$ contributes equally to the $J=1/2$ and $J=3/2$ doublet splittings. The parity-dependent spin-rotation term $H_p$~\cite{Jadbabaie2023} contributes differently to the two splittings and accounts for their asymmetry.
An analogous term, with coefficient $p_\Pi$, was introduced in fits
to millimeter-wave spectra of the first bending levels of CaOH, SrOH,
and BaOH~\cite{Fletcher1995}.

To relate Eq.~\eqref{eq:cor-matrix} to $H_p$, we use the two
components of the effective spin to represent the states labeled by
$\Omega=\pm1/2$. The lowering operator satisfies
$S_-|\Omega=+1/2\rangle=|\Omega=-1/2\rangle$. We use the electronic
functions in brackets in Eq.~\eqref{eq:internal-phase} and the same
polar bending function $\chi(\theta)$ for both $m=\pm1$ states of
$v_2=1$. In the reverse part of the Coriolis interaction, the
electronic matrix element gives $M(\theta)e^{2i\varphi}$, see Eq.~\eqref{eq:coupling-phase}. Averaging over $\theta$ as in
Eq.~\eqref{eq:average} gives the operator
\begin{equation}
 H_{\rm rev}=-B_R\overline M J_-S_-e^{2i\varphi}+\text{H.c.}
 \label{eq:averaged-reverse-coriolis}
\end{equation}
The matrix element of $e^{2i\varphi}$ between the $v_2=1$ functions
with $m=-1$ and $m=+1$ is one. Together with the rotational matrix
element $J+1/2$, it gives Eq.~\eqref{eq:cor-matrix}.

For $S=1/2$, $S_-^2=0$, so $N_-S_-=(J_--S_-)S_-=J_-S_-$. The
spectroscopic term $H_p$ therefore contains the same product of
operators, $J_-S_-e^{2i\varphi}$, with coefficient $p_G/2$. We compare the matrix elements of the two operators at fixed $N$ in the spectroscopic basis of Ref.~\cite{Jadbabaie2023}. The reverse Coriolis term then contributes
\begin{equation}
 p_G^{\rm proj}=-2B_R\overline M.
 \label{eq:pg}
\end{equation}
The superscript $\mathrm{proj}$ means that we take matrix elements
of the reverse Coriolis term between the two $v_2=1$ bending
functions $\chi(\theta)e^{\pm i\varphi}/\sqrt{2\pi}$.

For $N=1$, coupling to $S=1/2$ gives $J=1/2$ and $3/2$. At each
$J$, the symmetric and antisymmetric combinations of the two
case~(b) states with $m=\pm1$ have parities $+$ and $-$,
respectively~\cite{Jadbabaie2023}. The energy
difference $\Delta_J=E(J,+)-E(J,-)$ is twice the real matrix
element of $H^{\rm (b)}$ between the two $m$ states at that $J$.
The spectroscopic Hamiltonian gives~\cite{Jadbabaie2023}:
\begin{equation}
 \Delta_{1/2}=-2q_G-p_G,\qquad \Delta_{3/2}=-2q_G+p_G/2.
 \label{eq:case-b-splittings}
\end{equation}
The $q_G$ term cancels when we subtract the two splittings.
From Eq.~\eqref{eq:pg}, the reverse Coriolis term gives
\begin{equation}
 \bigl(\Delta_{1/2}-\Delta_{3/2}\bigr)_{\rm rev}
 =-\tfrac{3}{2}p_G^{\rm proj}
 = 3B_R\overline M.
 \label{eq:asymmetry}
\end{equation}
We use Eq.~\eqref{eq:asymmetry} to compare the direct contribution of this term with the spectroscopically obtained difference between the splittings. Ref.~\cite{Petrov2024Parity} diagonalized the Hamiltonian at fixed $R$ and $r$ in a coupled basis with $\ell\leq30$ and $m=0,\pm1,\pm2$. This calculation includes mixing between basis states where symmetry allows it. That work associated $p_2$ with $p_G$ by examining how the level spacings change when the reverse coupling is included.

\section{Results and discussion}

The matrix element in Eq.~\eqref{eq:target} was calculated at $\theta=10^\circ,20^\circ,\ldots,50^\circ$. For $v_2=1$, the probability of a bend angle above $50^\circ$ is less than 2\%. The distances $R$ and $r$ were fixed as in Ref.~\cite{Petrov2024Parity}. $B_R/h$ was set to 7329~MHz to reproduce the measured rotational constant of $^{174}$YbOH, and $B_r/(hc)$ was set to 19.6~cm$^{-1}$ to reproduce the 24~MHz contribution from ordinary $\ell$-doubling.

A relativistic Hartree--Fock (RelHF) reference was used for the relativistic Fock-space coupled-cluster calculations with single and double excitations (FS-CCSD)~\cite{Lindgren1978,Kaldor1991,Visscher2001,Zaitsevskii2025,Oleynichenko2026}. The RelHF reference for closed-shell $\mathrm{YbOH}^{+}$ was obtained and the two-electron integrals were transformed with the {\sc dirac17} code~\cite{Dirac2017,Saue2020}. Neutral YbOH was treated in the zero-hole, one-particle sector using the {\sc exp-t} code~\cite{Oleynichenko2020}. The active space was defined by the two attachment spinors corresponding to the $\Omega=\pm1/2$ components of the $\widetilde X\,{}^2\Sigma^+$ state at the linear geometry. The virtual space was truncated at $150\,E_h$.

A generalized relativistic effective core potential (GRECP)~\cite{TitovMosyagin1999,TitovMosyagin2000Review,Mosyagin2010Review} was used for the 28 innermost electrons of Yb. The remaining 42 Yb electrons were treated explicitly. The uncontracted Dyall AE3Z basis was used for Yb~\cite{Gomes2010}, with the tight core functions omitted because of the GRECP. The aug-cc-pVDZ-DK and aug-cc-pVTZ-DK basis sets were used for H and O, respectively~\cite{Kendall1992,deJong2001}.

The FS-CCSD matrix elements were evaluated using the Hermitian formulation of the finite-order method~\cite{Zaitsevskii2025,Oleynichenko2026}, with terms retained through quadratic order in the cluster amplitudes. At the RelHF level, the same property integrals were used to evaluate matrix elements between the two attachment spinors. For each method and bending angle, the $2\times2$ matrix of $J_z^{\rm e}$ was diagonalized. With the electronic functions and phases chosen as described above, the reverse matrix element $M(\theta)$ was real and positive at all calculated angles.

For the vibrational average~\eqref{eq:average}, we based
$V(\theta)$ on the bending potential used in Ref.~\cite{Petrov2024Parity},
taken from the potential-energy surface of Ref.~\cite{Zakharova2021}.
$V(\theta)-V(0)$ was scaled by 0.978 to reproduce the measured
bending term origin~\cite{Jadbabaie2023}.

\begin{figure}[!htbp]
\centering
\includegraphics[width=\columnwidth]{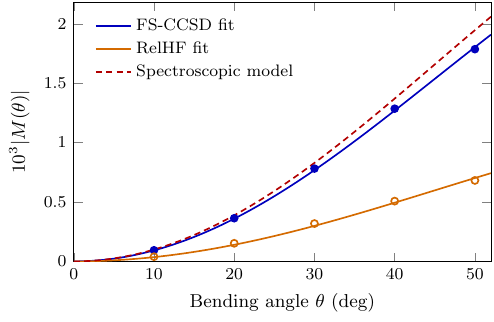}
\caption{Calculated electronic matrix element $M(\theta)$ at the RelHF
(open circles) and FS-CCSD (filled circles) levels. The solid curves
are fits to Eq.~\eqref{eq:p2}. The dashed curve uses the coefficient
$p_2/h=125.9$~MHz from Ref.~\cite{Petrov2024Parity}.}
\label{fig:curve}
\end{figure}

Figure~\ref{fig:curve} and Table~\ref{tab:curve} show the calculated values of $M(\theta)$. We fit the five points for each method to Eq.~\eqref{eq:p2} by least squares and obtain $|p_2|/h=45.4$~MHz for RelHF and 116.67~MHz for FS-CCSD. The largest relative deviation of the fit from the calculated values is 9.1\% for RelHF and 1.7\% for FS-CCSD. Both calculations mainly follow the $\sin^2\theta$ dependence used in Ref.~\cite{Petrov2024Parity}, with smaller deviations for FS-CCSD. Including electron correlation substantially increases $|p_2|$ and hence the coupling strength.

\begin{table}[t]
\caption{Calculated matrix elements and the coefficient obtained at each
angle,
$|p_2(\theta)|=2B_R|M(\theta)|/\mathcal P_{22}(\theta)$.
For exact $\sin^2\theta$ dependence, this coefficient is independent
of $\theta$.}
\label{tab:curve}
\begin{tabular}{@{}crrrr@{}}
\toprule
 & \multicolumn{2}{c}{$10^3 |M(\theta)|$}
 & \multicolumn{2}{c}{$|p_2(\theta)|/h$ (MHz)}\\
\cmidrule(lr){2-3}\cmidrule(l){4-5}
$\theta$ (deg) & RelHF & FS-CCSD & RelHF & FS-CCSD\\
\midrule
10 & 0.0397 & 0.0940 & 49.97 & 118.28\\
20 & 0.1524 & 0.3634 & 49.43 & 117.89\\
30 & 0.3186 & 0.7816 & 48.37 & 118.63\\
40 & 0.5076 & 1.2859 & 46.62 & 118.10\\
50 & 0.6817 & 1.7868 & 44.09 & 115.55\\
\bottomrule
\end{tabular}
\end{table}

\begin{table}[!htbp]
\caption{Least-squares fits of the FS-CCSD data to
$2B_R M(\theta)\simeq\sum_\lambda p_\lambda\mathcal P_{\lambda 2}(\theta)$.
All five angles are weighted equally. The coefficients $p_\lambda/h$
are given in MHz. The root-mean-square (RMS) residual is evaluated
from the differences between the fitted and calculated values of $M(\theta)$.}
\label{tab:harmonics}
\begin{tabular}{@{}crrrr@{}}
\toprule
$\lambda$ & $p_2/h$ & $p_3/h$ & $p_4/h$ & $10^6\,\mathrm{RMS}$ \\
\midrule
2       & 116.67 & ---   & ---      & 12.074 \\
2, 3    & 106.50 & 5.42  & ---      &  4.483 \\
2, 4    & 113.24 & ---   & 1.54     &  5.073 \\
2, 3, 4 &  56.96 & 45.76 & $-11.74$ &  0.413 \\
\bottomrule
\end{tabular}
\end{table}

Table~\ref{tab:harmonics} shows how the coefficients change and the RMS residual decreases when one includes higher harmonics. For FS-CCSD, the one-term fit ($\lambda=2$) gives $p_G^{\rm proj}/h=-10.17$~MHz. The three fits that include higher harmonics give $p_G^{\rm proj}/h$ values between $-10.31$ and $-10.28$~MHz. At the midpoint of this range, the reverse Coriolis term contributes 15.44~MHz to the splitting difference given by Eq.~\eqref{eq:asymmetry}. With the same bending wave function and a single harmonic ($\lambda=2$), the contribution to the splitting difference increases from 5.94~MHz at the RelHF level to 15.26~MHz at the FS-CCSD level, highlighting the importance of electron correlation. For comparison, the reported spectroscopic value $p_G/h=-11(1)$~MHz~\cite{Jadbabaie2023} corresponds to a splitting difference of $16.5(1.5)$~MHz. The calculated values of $p_G^{\rm proj}/h$ are also close to the value of $-10.3$~MHz adopted for $p_G/h$ in Ref.~\cite{Takahashi2026}. In that work, several spectroscopic parameters were adjusted manually within their uncertainties to better reproduce the measured electric- and magnetic-field sensitivities of the clock transitions.

\section{Conclusion}

We calculated \textit{ab initio} the electronic matrix element $\langle\Psi_{-1/2}|J^{\rm e}_+|\Psi_{+1/2}\rangle$ that contributes to the asymmetry of $\ell$-doubling in YbOH. Its angular dependence is close to the $\sin^2\theta$ form used in the spectroscopic model of Ref.~\cite{Petrov2024Parity}. Electron correlation substantially increases the coupling. After averaging over the bending wave function, this coupling contributes to parity-dependent spin rotation and increases the $J=1/2$ splitting relative to the $J=3/2$ splitting. The calculated contribution is consistent with the spectroscopic estimate of the asymmetry. The present approach can be extended to higher bending levels of YbOH~\cite{Zhang2021Branching} by evaluating matrix elements of the angle-dependent electronic coupling between the relevant bending states. The method can also be applied to estimate the contribution of parity-dependent spin rotation to bending-state parity splittings in other linear molecules with a $^2\Sigma^+$ ground state, such as SrOH~\cite{Fletcher1995} and RaOH, whose parity doublets are of interest for $e$EDM searches~\cite{Sawaoka2026,ZakharovaPetrovRaOH2021}. For $\mathrm{LuOH}^{+}$, calculating the same electronic coupling would complement predictions of ordinary $\ell$-doubling that include OH stretching~\cite{Kurchavov2025LuOH}. High-resolution spectroscopy of cold $^{226}$RaOH has resolved spin-rotation structure in transitions from $\widetilde X(000)$~\cite{Conn2026}.

\section{Acknowledgment}
Electronic structure calculations were carried out using computing resources of the federal collective usage center Complex for Simulation and Data Processing for Mega-science Facilities at National Research Centre ``Kurchatov Institute'', http://ckp.nrcki.ru/.

Calculations of the asymmetry parameter were supported by the Russian Science Foundation grant no. 24-12-00092. Electronic calculations of energies were supported by the Foundation for the Advancement of Theoretical Physics and Mathematics “BASIS” Grant according to Project No. 24-1-1-36-1.

\bibliography{references}

\end{document}